# A Stable Aqueous Silver/Silver Chloride Reference Electrode with an Operational Temperature Window from 233K to 353K for Extreme Environments and Space Applications

Vijay Vaiyadurai[1] and Shrihari Sankarasubramanian [1, 2, *]

[1] Department of Biomedical Engineering and Chemical Engineering, University of Texas at San Antonio, San Antonio, TX 78249, USA.

[2] Department of Mechanical, Aerospace and Industrial Engineering, University of Texas at San Antonio, San Antonio, TX 78249, USA.

[*] Corresponding author e-mail: shrihari.sankarasubramanian@utsa.edu

## Abstract

Reliable reference electrodes (REs) are essential for accurate electrochemical measurements in extreme environments, including space missions, polar regions, and cryogenic systems. The electrolyte in conventional aqueous reference electrodes typically freeze under these conditions, rendering them unusable. To address this gap, we report on the development and validation of a custom Ag/AgCl | 5.49M LiCl reference electrode designed to operate between −40 °C (233 K) and +80 °C (353 K). This reference electrode demonstrated stable and reproducible performance during cyclic voltammetry of the ferrocyanide/ferricyanide $[Fe(CN)_6]^{3-/4-}$ redox couple across the full temperature range. The reference potential of this RE was established through Nernstian calculations and measurements against the reversible hydrogen electrode (RHE), including liquid junction potential correction, and showed remarkable agreement between theoretical (0.155 V vs. standard hydrogen electrode, SHE) and experimental (0.152 V vs. SHE) values. The pH-dependent open circuit potential (OCP) measurements showed an ideal Nernstian response of ~60 mV/pH. This work introduces the Ag/AgCl | 5.49M LiCl system as a new reference electrode standard for electrochemical applications in space missions to water worlds - including the Moon, Mars, Europa, Enceladus, and other ocean worlds, as well as in cryogenic systems and harsh terrestrial environments where conventional systems fail.

**Keywords:** Silver/Silver chloride, Reference electrode, ISRU, Space application, Sub-zero temperature

## Introduction

In recent years, both government agencies and private space enterprises have intensified their efforts to explore the solar system, with particular emphasis on understanding the origin and evolution of planetary bodies capable of supporting life.[1-3] Future missions dedicated to establishing a sustained human presence beyond Earth are expanding exploration activities on the Moon, Mars, and the moons of Jupiter.[4-7]

Electrochemical systems are key technologies in this context, valued for straightforward system design and gravity-independent operation. Electrochemical systems enable *in-situ* resource utilization (ISRU; i.e., “living off the land” on a non-terrestrial body), facilitate environmental monitoring, and provide critical life support functions.[8-13] As space missions increase in complexity and distance from the Earth, the demand for robust and resilient electrochemical systems suited to extraterrestrial conditions also grows.[14, 15]

Electrochemical sensing has played an important role in space systems for human health monitoring, near real-time analysis of geological samples and in systems designed for life detection. For example, the Phoenix lander, equipped with the Wet Chemistry Laboratory (WCL), landed on Mars in 2008 and used ion-selective electrodes (ISEs) to conduct the first wet chemical analysis of Martian soil. This technology detected perchlorates and provided essential data on Mars’s chemical environment and water activity.[16, 17] Notably, the WCL incorporated heaters and was designed to conduct experiments between 0 °C to 40 °C with most experiments occurring between 5 °C to 10 °C.[16] This is significantly above the average Martian ambient temperature (the sampling temperature) of -36 °C and one of the factors necessitating is the operational temperature window of the electrochemical sensor package. Building on this foundation, researchers are developing advanced electrochemical biosensors for life detection on Europa, Enceladus, and Ganymede, which are believed to have subsurface oceans.[18] They have demonstrated electrochemical detection of biologically relevant redox species such as flavins, porphyrins, and quinones in terrestrial ocean analogs, all of which are linked to microbial metabolism.[18] These experiments were again carried out at room temperature and not the sub-zero temperatures expected to be encountered in the ocean worlds of interest. For future crewed missions, electrochemical sensing will enable real-time analysis of atmospheric gases (e.g.,$CO_2$, $O_2$, $NH_3$), environmental contaminants, and biomarkers of astronaut health, such as cortisol.[19, 20]

The accuracy and reliability of electrochemical measurements have been fundamental to the success of a wide range of space technologies, from mining and *in-situ* resource utilization (ISRU) to life detection and astronaut health monitoring. To date, each planetary body has presented unique environmental challenges, including variations in atmospheric composition, pressure, temperature, and chemical complexity. For electrochemical systems to function effectively under such extreme yet dynamic conditions, they depend heavily on a stable, well-defined reference potential; therefore, the design of dependable reference electrodes (REs) becomes a foundational requirement in space electrochemistry.

Among these variables, temperature is especially critical. Future missions to other planets will require electrochemical measurements at sub-zero temperatures; these measurements must yield reliable redox potentials and allow reaction kinetics to be measured against a stable reference electrode. Laboratory studies on Earth mostly depend on well-characterized REs such as the Reversible Hydrogen Electrode (RHE), Saturated Calomel Electrode (SCE), and Saturated Silver/Silver Chloride (Ag/AgCl).[21-23] However, these REs are not suitable for extraterrestrial environments. The most critical limitation is that their internal solutions freeze at $T < 0$ °C, which slows ion mobility, disrupts electrode potentials, and increases the internal resistance of the electrochemical system. As a result, the reference potential becomes unstable and non-reproducible, introducing serious error into electrochemical measurements.

In space applications, researchers often resort to using pseudo-reference electrodes such as silver or bare platinum wires.[24] However, these lack a known, stable equilibrium potential, which weakens the reliability of quantitative potential-dependent measurements. Salt bridges have been used to separate a low temperature reaction chamber from a reference electrode at room temperature but the temperature gradients they introduce into the system,[25, 26] lead to shifts in the working-electrode potential according to the temperature-dependent Nernst equation.

$$E = E^0 - \frac{RT}{F}\ln[Q] \tag{1}$$

In this expression, temperature affects both the standard potential ($E°$) and the reaction quotient (Q) of the system.[21] The measured potential reflects an inaccurate average if the reference electrode and the working compartment are not in thermal equilibrium, undermining quantitative studies.

To avoid freezing of REs at low temperatures, researchers have explored the use of organic solvents in the internal filling solution, such as ethylene glycol (EG).[27] Although EG depresses the freezing point, EG–water mixtures become very viscous at sub-zero temperatures, greatly reducing ionic mobility and slowing the response of the reference potential. These systems also create an ill-defined liquid junction potential (LJP) at the water–EG interface, making it difficult to determine the true electrode potential. EG is also mildly toxic, raising safety concerns, especially during large-scale implementations or crewed missions in space.

To overcome these limitations, we have developed and validated an Ag/AgCl reference electrode with a 5.49M LiCl liquid electrolyte capable of operating across a wide temperature range from 233 K to 353 K (−40 °C to 80 °C). This reference electrode will enable new capabilities in *in-situ* and sub-zero electrochemical measurements, allowing breakthroughs in environmental monitoring, resource utilization, and biosignature detection, while expanding our fundamental understanding of chemical processes in the most extreme extraterrestrial environments.

## Experimental

### *Reagents*

Lithium chloride (LiCl, 98.5%), potassium ferricyanide ($K_3[Fe (CN)_6]$, 99%), and hydrochloric acid (HCl, 36.5 to 38% w/w) were obtained from Fisher Chemical. Magnesium perchlorate hexahydrate ($Mg(ClO_4)_6. H_2O$, 99%) was obtained from Thermo Scientific. pH reference standard buffer solutions (4 & 7) were obtained from VWR.

### *Reference electrode construction*

The reference electrode body (9.5 mm outer diameter (OD), and a body length of 19 cm) from Pine Instruments (part number RREF0021) consisted of a silver wire enclosed in a borosilicate glass tube with a ceramic frit on one end and the ability to fill the glass tube with our solution of choice. Electrical connection was made via a brass pin, 1.6 mm in diameter and 8.5 mm in length. An aqueous 5.49M LiCl solution was used to fill the internal compartment, creating a custom-filled Ag/AgCl | 5.49M LiCl reference electrode. This electrode was used for measurements of open circuit potential (OCP). We assembled a low-profile silver pseudo-reference electrode (Pine Instruments part number AFREF003093) using a similar procedure. The low-profile electrode used a ceramic frit, a 1 mm metal pin electrical connection and the electrode body diameter was 3.4 mm with a length of 93 mm. Cyclic voltammetry (CV) at different temperatures was conducted using this low-profile RE.

### *Instrumentation*

The electrochemical experiments were performed using a Pine Research WaveDriver 200 potentiostat for OCP measurements and an Admiral Instruments Squidstat Plus potentiostat for CV measurements. CV experiments were conducted in a Tenney environmental chamber, with a temperature range of −75 °C to +200 °C, with a control accuracy of ±1 °C. VWR Symphony pH meter (Model B30PCI) was used for pH measurements, equipped with a 110-gel epoxy pH electrode.

### *Electrochemical Measurements*

OCP measurements were performed at 25 °C using a two-electrode configuration. The lab-made silver pseudo-reference electrode with 5.49 M LiCl functioned as the working electrode, and a Gaskatel reversible hydrogen electrode (RHE) served as the counter/reference electrode in the experimental setup. HCl solutions of different molarities (pH 0 and 1) and standard buffer solutions (pH 4 and 7) were used for OCP measurements.

The CV stability test was performed using a three-electrode configuration: a glassy carbon (GC) working electrode (OD = 3 mm), a platinum (Pt) coil counter electrode, and our custom-built Ag/AgCl | 5.49M LiCl reference electrode. The electrolyte solution was 10 mM potassium ferricyanide in 2.8 M magnesium perchlorate; ferricyanide served as the redox indicator and magnesium perchlorate as the supporting electrolyte. The CV stability test was conducted across a temperature range of −40 °C to +80 °C by measuring 500 CV cycles at 100 mV/s at each temperature (−40 °C, −30 °C, −20 °C, −10 °C, 4 °C, 25 °C, 50 °C, 80 °C). The working electrode was polished with a 0.05 µm alumina suspension before every temperature study to ensure reproducible electrochemical performance. For the stability test using cyclic voltammetry, the chamber with the cell was equilibrated at each set temperature for 30 minutes before the experiment began.

## **Results and Discussion**

### *The LiCl electrolyte*

Lithium chloride (LiCl) was selected because of its exceptional antifreeze properties and compatibility with aqueous electrochemical systems.[28,29] Among commonly used electrolytes such as KCl, LiOAc, $KNO_3$, $NH_4NO_3$, and $Li_2SO_4$, saturated LiCl solutions are the most effective in depressing the freezing point.[23] In fact, LiCl exhibits the lowest freezing point of all common inorganic salts, making it the most suitable electrolyte for cryogenic and sub-zero electrochemical applications. As Figure 1(a) shows, the freezing point of LiCl solutions declines sharply with molarity. The solution freezing temperature is <−60 °C when the concentration exceeds 5 M. This characteristic enables the fabrication of reference electrolytes that remain liquid even at sub-zero temperatures. Figure 1(b) illustrates the physical state of 5.49M LiCl solutions at 25 °C and −40 °C, clearly demonstrating that the sample remains liquid at sub-zero temperatures. For accuracy, the reference electrode’s stability and electrochemical reversibility were examined over the expected temperature range. In addition, its stability over a pH range was compared with that of a standard saturated Ag/AgCl reference electrode.

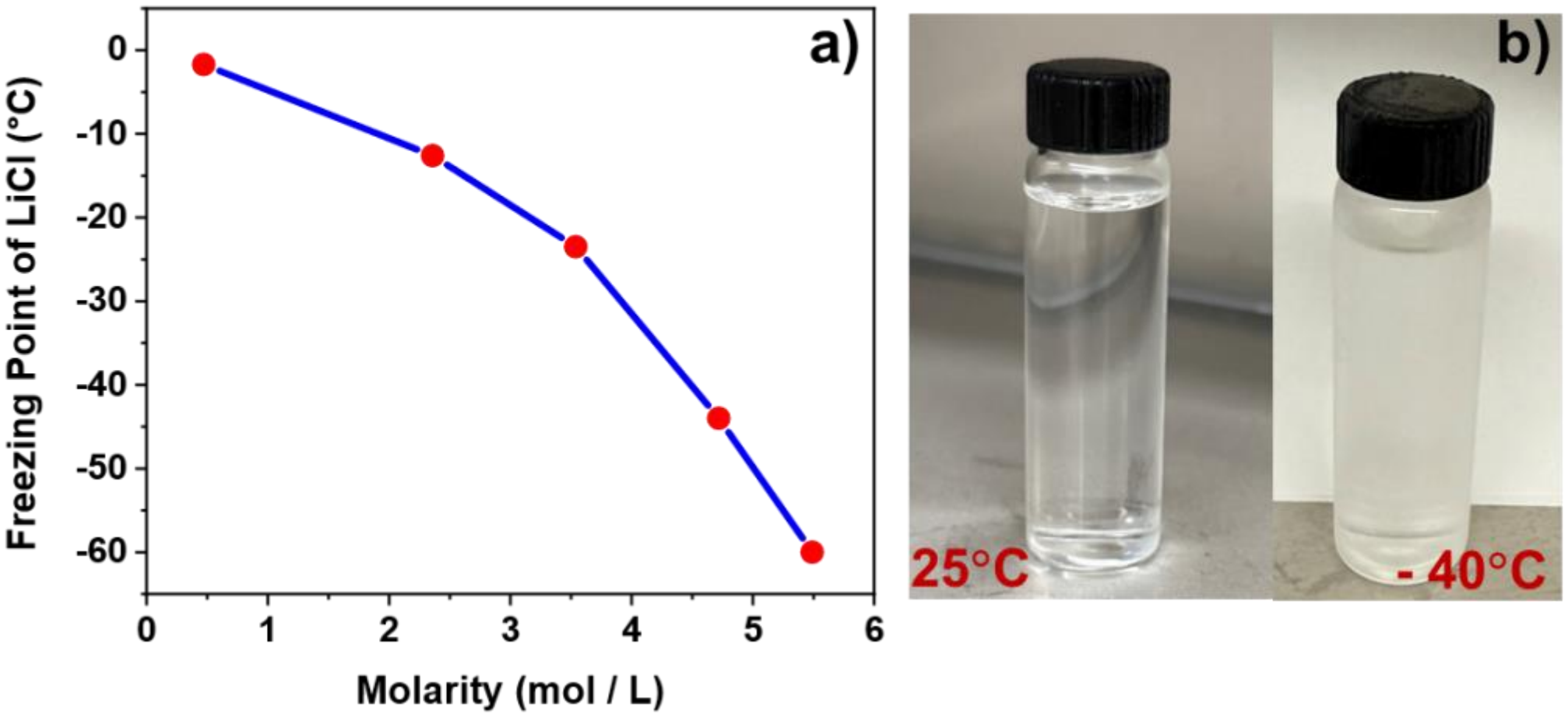

**Figure 1. (a)** Freezing-point curve of LiCl solution as a function of solution molarity, **(b)** Pictures of 5.49M LiCl solutions held at 25 °C and −40 °C for 24 h.

*Temperature effect and reference electrode stability*

To establish the thermal and electrochemical reliability of the custom Ag/AgCl | 5.49M LiCl RE, it is important to use a reversible, well-defined redox couple. The International Union of Pure and Applied Chemistry (IUPAC) considers the ferrocyanide–ferricyanide ($[Fe (CN)_6]^{3-}/[Fe (CN)_6]^{4-}$) system a standard redox couple for this purpose.[30] Its well-characterized thermodynamics, rapid electron-transfer kinetics, and outer-sphere reaction mechanism minimize surface interactions.[31] Rock (1966) and Murray & Rock (1968) showed that the standard electrode potential of this system can be determined junction-free using methods such as cation-sensitive glass electrodes, confirming +361 ± 0.5 mV vs RHE at 25 °C with negligible junction effects[32, 33] Early studies by Kolthoff and Tomsicek (1935) and by Lewis and Sargent (1909) also established its electrochemical reversibility across varying ionic strengths.[34,35] Given that the system remains stable across a range of temperatures and is sensitive to solvent dynamics, it serves as an ideal benchmark to evaluate how novel reference electrodes perform and whether they exhibit potential drift over the course of use.

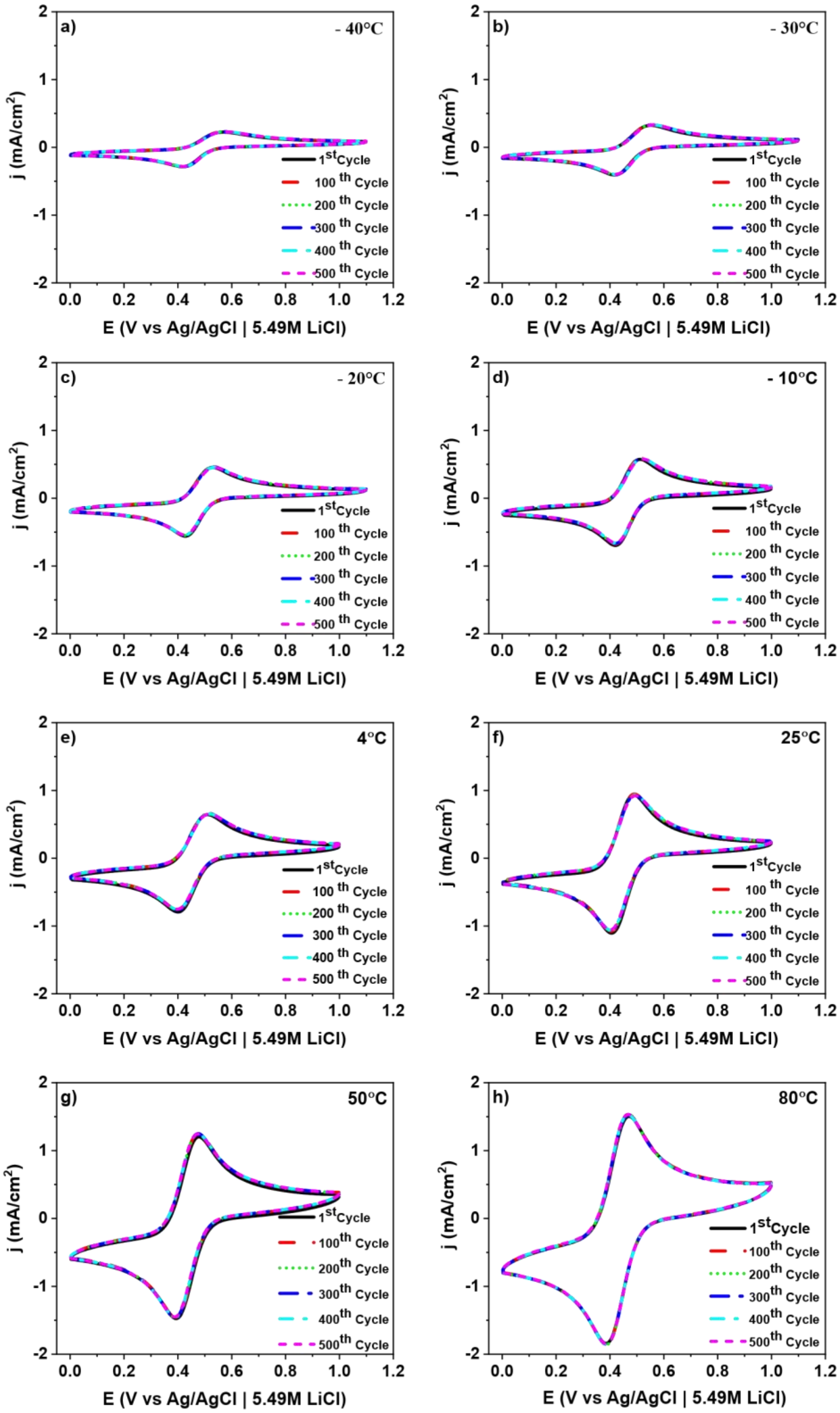

a) - 40°C
j (mA/cm$^2$)
2
1
0
-1
-2
0.0 0.2 0.4 0.6 0.8 1.0 1.2
E (V vs Ag/AgCl | 5.49M LiCl)
$1^{st}$ Cycle
$100^{th}$ Cycle
$200^{th}$ Cycle
$300^{th}$ Cycle
$400^{th}$ Cycle
$500^{th}$ Cycle

b) - 30°C
j (mA/cm$^2$)
2
1
0
-1
-2
0.0 0.2 0.4 0.6 0.8 1.0 1.2
E (V vs Ag/AgCl | 5.49M LiCl)
$1^{st}$ Cycle
$100^{th}$ Cycle
$200^{th}$ Cycle
$300^{th}$ Cycle
$400^{th}$ Cycle
$500^{th}$ Cycle

c) - 20°C
j (mA/cm$^2$)
2
1
0
-1
-2
0.0 0.2 0.4 0.6 0.8 1.0 1.2
E (V vs Ag/AgCl | 5.49M LiCl)
$1^{st}$ Cycle
$100^{th}$ Cycle
$200^{th}$ Cycle
$300^{th}$ Cycle
$400^{th}$ Cycle
$500^{th}$ Cycle

d) - 10°C
j (mA/cm$^2$)
2
1
0
-1
-2
0.0 0.2 0.4 0.6 0.8 1.0 1.2
E (V vs Ag/AgCl | 5.49M LiCl)
$1^{st}$ Cycle
$100^{th}$ Cycle
$200^{th}$ Cycle
$300^{th}$ Cycle
$400^{th}$ Cycle
$500^{th}$ Cycle

e) 4°C
j (mA/cm$^2$)
2
1
0
-1
-2
0.0 0.2 0.4 0.6 0.8 1.0 1.2
E (V vs Ag/AgCl | 5.49M LiCl)
$1^{st}$ Cycle
$100^{th}$ Cycle
$200^{th}$ Cycle
$300^{th}$ Cycle
$400^{th}$ Cycle
$500^{th}$ Cycle

f) 25°C
j (mA/cm$^2$)
2
1
0
-1
-2
0.0 0.2 0.4 0.6 0.8 1.0 1.2
E (V vs Ag/AgCl | 5.49M LiCl)
$1^{st}$ Cycle
$100^{th}$ Cycle
$200^{th}$ Cycle
$300^{th}$ Cycle
$400^{th}$ Cycle
$500^{th}$ Cycle

g) 50°C
j (mA/cm$^2$)
2
1
0
-1
-2
0.0 0.2 0.4 0.6 0.8 1.0 1.2
E (V vs Ag/AgCl | 5.49M LiCl)
$1^{st}$ Cycle
$100^{th}$ Cycle
$200^{th}$ Cycle
$300^{th}$ Cycle
$400^{th}$ Cycle
$500^{th}$ Cycle

h) 80°C
j (mA/cm$^2$)
2
1
0
-1
-2
0.0 0.2 0.4 0.6 0.8 1.0 1.2
E (V vs Ag/AgCl | 5.49M LiCl)
$1^{st}$ Cycle
$100^{th}$ Cycle
$200^{th}$ Cycle
$300^{th}$ Cycle
$400^{th}$ Cycle
$500^{th}$ Cycle

**Figure 2. (a-h)** Cyclic voltammograms of 10 mM potassium ferricyanide in 2.8 M $Mg(ClO_4)_2$ supporting electrolyte at different temperatures over 500 cycles using Ag/AgCl | 5.49M LiCl reference electrode. The measurements were done at a scan rate of 100 mV/s between −40 °C and 80 °C using a GC working electrode and Pt spiral counter electrode.

The CVs of the ferricyanide/ferrocyanide redox couple are shown in Figure 2. The cathodic and anodic peak currents increased consistently with temperature. For example, at −40 °C, the cathodic peak current density ($I_{p,c}$) was −281.55 $\mu A/cm^2$, while at 80 °C it reached −1850 $\mu A/cm^2$, representing a 6.5-fold increase. Over the same temperature range, the anodic peak current density ($I_{p,a}$) increased from 230.62 $\mu A/cm^2$ to 1532.74 $\mu A/cm^2$. These substantial increases in peak currents correspond to higher diffusion coefficients at elevated temperatures, as described by the Stokes–Einstein relation, and reduced solvent viscosity.[36] Although currents are lower at −40 °C, the reaction remains reversible and reproducible, demonstrating robust electrochemical performance at sub-zero temperatures. The redox couple’s reversibility (i.e., peak-to-peak separation) and overall CV profile remained consistent over 500 cycles, with only gradual and bounded changes in potential observed across the temperature range from −40 °C to 80 °C. Quantitatively, the cumulative voltage drift in the half-wave potential ($E_{1/2}$) (i.e., change in the measured $E_{1/2}$ value), calculated from 495 consecutive cycles and extrapolated over six months, ranged from 9 mV to 112 mV after 6 months across the investigated temperature range, as summarized in Supplementary Table S3. This low predicted long-term change in measured $E_{1/2}$ shows that this new RE is as stable as conventional Ag/AgCl systems. Re-calibration and possible re-building of the RE (i.e., draining and replacing the fill electrolyte, polishing and reforming the AgCl layer on the Ag wire) every 6-months is recommended.

### *Electrode potential of the LiCl-based reference electrode*

The electrochemical potential of any reference electrode is fundamentally governed by equilibrium thermodynamics and is accurately described by the Nernst equation. For a general redox system:

$$O\text{x} + n\text{e}^{-} \rightleftharpoons R\text{ed} \tag{2}$$

Here, Ox and Red refer to the oxidized and reduced forms, respectively, and n denotes the number of electrons transferred during the electrochemical process.

The Nernst equation relates electrode potential to activities as:

$$E = E^0 - \frac{RT}{nF} ln \Pi a_i^{s_i} \tag{3}$$

where $E^0$ is the standard electrode potential, $R$ is the universal gas constant, $T$ is the absolute temperature (in Kelvin), $n$ is the number of electrons involved in the redox process, $F$ is the Faraday constant. $a_i$ is the activity of species $i$ and $s_i$ is the stoichiometric coefficient of species $i$ respectively. Because our reference electrode shares similar chemistry to Ag/AgCl, we consider the Ag/AgCl redox equilibrium:[37]

$$AgCl_{(s)} + e^- \leftrightharpoons Ag_{(s)} + Cl^-_{(aq)} \tag{4}$$

To confirm that our in-house reference does in fact operate through this mechanism, we examined the Ag wire after conditioning in 5.49M LiCl. Upon immersion, the metallic Ag surface is expected to undergo oxidation, forming a thin $AgCl_{(s)}$ layer in equilibrium with the concentrated chloride environment. We experimentally verified this surface chemistry using scanning electron microscopy (SEM) and energy-dispersive X-ray spectroscopy (EDAX). SEM images collected along the entire length of the conditioned wire revealed a uniform surface layer of AgCl formed along the immersed length of the wire. EDAX elemental mapping showed clear and continuous distributions of Ag and Cl across the surface, confirming the presence of $AgCl_{(s)}$, as shown in Figure 3c-f. The corresponding EDAX spectra acquired from the middle, bottom, and tip regions (shown in Supplementary Figure S1 a-d) show only Ag and Cl signals, with no detectable Li, confirming that the surface layer forms as Ag/AgCl via interfacial oxidation of Ag in a chloride-rich solution rather than from precipitation of LiCl salt. As evidence that the AgCl layer forms due to contact between the polished silver wire and the concentrated LiCl solution, we note that the top portion of the wire which was not in contact with the fill electrolyte only shows EDAX signals for Ag.

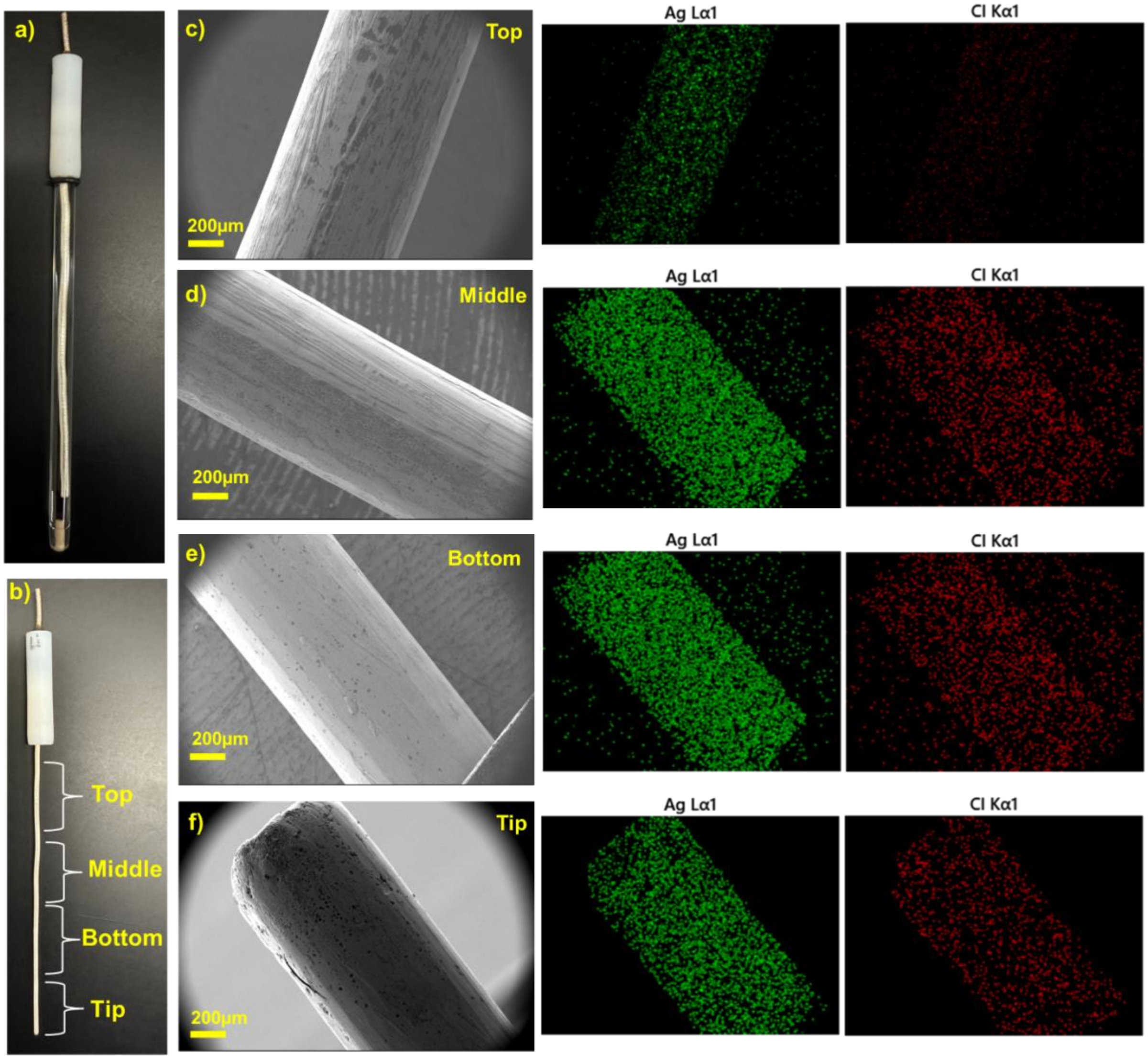

**Figure 3.** (a) Ag wire immersed in 5.49M LiCl prior to conditioning. (b) Conditioned Ag/AgCl wire showing the top, middle, bottom, and tip regions. (c–f) SEM images from these regions with corresponding EDAX elemental maps for Ag (green) and Cl (red), confirming uniform $AgCl_{(s)}$ formation along the entire wire surface, consistent with an Ag/AgCl | 5.49M LiCl reference electrode.

This experimentally verified formation of an $AgCl_{(s)}$ layer confirms that the electrode behaves as a classical Ag/AgCl system, allowing its potential to be described entirely by the Ag/AgCl | $Cl^{-}$ equilibrium. Therefore, because the activities of the solids (Ag and AgCl) are constant, the Nernst equation reduces to a dependence on chloride activity:

$$E = E^{0} - \frac{RT}{F} \ln[a_{Cl^{-}}] \tag{5}$$

Equation (5) indicates that the electrode potential varies predictably with the activity of chloride ions. Commercial Ag/AgCl reference electrodes commonly use internal chloride concentrations of 1 M, 3 M, and saturated KCl (~ 4 M), each giving a distinct potential versus RHE. The standard potential of an Ag/AgCl electrode in saturated KCl is +0.199 V vs RHE at 25. In this work, the use of 5.49 M LiCl provides an even higher chloride activity, extending antifreeze performance and the thermal operating range while maintaining Nernstian behavior. The elevated concentration helps stabilize the potential across different temperature ranges.

To establish the standard potential of the custom Ag/AgCl | 5.49M LiCl reference electrode, we combined theoretical Nernst calculations with experimental open-circuit potential (OCP) measurements. Using the Nernst equation, the theoretical potential for Ag/AgCl | 5.49M LiCl is:

$$E_{Ag/AgCl\,|\,5.49\,M\,LiCl} = E^{0}_{Ag/AgCl} - \frac{RT}{F} \log\,[a_{Cl^{-}}] \tag{6}$$

Where $E^{0}_{Ag/AgCl}$ is the electrode potential of the Ag/AgCl RE with saturated 4M KCl (+0.199V vs RHE at 25 °C), $a_{Cl^{-}}$ is the chloride activity for 5.49 M LiCl, $R$ is the ideal gas constant (8.314 $J.mol^{-1}.K^{-1}$), $T$ is the temperature (298.15 K (25 °C)), $F$ is the Faraday constant (96485 $C.mol^{-1}$). Using the chloride activity under ideal conditions, the theoretical potential of the Ag/AgCl | 5.49 M LiCl RE was determined to be $E_{theoretical}$ = 0.155V vs RHE at pH = 0.

Experimentally, the OCP of our RE was measured against RHE in 1 M HCl (pH = 0) over 24 hours. The recorded value, $E_{observed}$ = 0.175 V, included the liquid junction potential (LJP) at the interface between the internal 5.49M LiCl and external 1 M HCl (Figure 5(a) shows the OCP vs. time curve). We corrected the LJP using the Henderson equation, a widely accepted approach for estimating interfacial potentials under steady-state, diffusion-dominated transport with ideal dilute behavior and negligible electroosmotic flow.[21, 38, 39] The Henderson equation is particularly well suited for our system involving known ionic concentrations and offers a simple, analytically tractable alternative when comprehensive ion transport data is unavailable. Unlike the Nernst–Planck equation, which requires detailed knowledge of individual ion diffusion coefficients, mobilities, and assumes stationary ion flux, the Henderson equation provides a practical solution under diffusion-dominated conditions.[40] This makes it especially advantageous in high-ionic-strength environments such as 5.49M LiCl, where complex ion–solvent interactions parameters render the Nernst–Planck equation difficult to apply in practice.

It is noted that the Henderson equation requires knowledge of the ionic composition of both phases and, therefore, cannot be uniquely applied when the external electrolyte composition is unknown. This limitation is general and applies to all reference electrodes. To assess the practical magnitude of this uncertainty, we evaluated liquid-junction potentials between 5.49M LiCl and a wide range of known external electrolytes (0.01–5 M HCl) using the Henderson equation at 25 °C, as shown in Figure 4a and summarized in Supplementary Table S2, the resulting junction potentials remain bounded within a limited range despite significant variations in external concentration.

Our RE was compared to a conventional Ag/AgCl RE employing a saturated KCl fill solution (Figure 4a). Conventional Ag/AgCl REs employ a KCl fill solution as the ratio of ionic mobilities of the $K^+$ and $Cl^-$ ion tends to 1. This minimizes the LJP at low external electrolyte concentrations. The ratio between the ionic mobilities of $Li^+$ and $Cl^-$ is ~0.5 and thus higher LPJs are expected compared to the conventional system. There was a ~10 mV difference in LJP between the conventional Ag/AgCl system and our system at 1.0M HCl external electrolyte composition, the difference drops to 5 mV as the external electrolyte concentration increases to 3 M. At 0.01 M external electrolyte concentration, we see a 40-mV difference between the two systems. This source of measurement error in our RE at low external electrolyte concentration is to be noted. Since aqueous systems with such low salt concentrations would typically have freezing points and boiling points comparable to water, the wider operational temperature window of the Ag/AgCl | 5.49M LiCl RE is not an advantage and a conventional Ag/AgCl RE can be used for electrolytes with such low salt concentrations.

By considering the $E_{LJP}$, the true potential of the Ag/AgCl | 5.49M LiCl reference electrode can be expressed as

$$E_{Ag/AgCl\,|\,5.49M\ LiCl}^{real} = E_{observed} - E_{RHE}^{0} + E_{LJP} \tag{7}$$

where $E_{RHE}^{0}$ is the half-cell standard reduction potential of the RHE at pH 0 (0 V at 25 °C). The observed potential, $E_{observed} = 0.175$V, was obtained from open-circuit potential (OCP) measurements against the RHE. The liquid junction potential determined using the Henderson equation was −23.62 mV for the junction between 5.49M LiCl and 1M HCl (calculations provided in the Supplementary Information). Accordingly, the corrected reference potential is

$$E_{Ag/AgCl\,|\,5.49M\ LiCl}^{real} = 0.175\ V + (-0.02362\ V) = 0.152\ V$$

This value closely matches the theoretical potential of 0.155 V, validating both the Nernstian behavior and the experimental calibration of the in-house Ag/AgCl | 5.49M LiCl reference electrode.

Since this reference electrode is designed for operation across a wide temperature range, the temperature dependence of the liquid junction potential was also evaluated. To extend the LJP analysis beyond room temperature, the temperature dependence of ionic transport properties was explicitly considered. The temperature coefficient, $\alpha$, was defined from the experimentally measured slope of molar conductivity with respect to temperature, according to [41, 42]

$$\alpha = \frac{1}{\Lambda^0} \left(\frac{\partial \Lambda}{\partial T}\right) (\text{deg}^{-1}) \tag{8}$$

This definition was used to extract $\alpha$ values from the measured 5.49M LiCl molar conductivity - temperature relationships. The calculated slope is shown in Supplementary Figure S2.

The resulting temperature coefficients were then applied in a first-order temperature correction for the limiting ionic molar conductivity equation. [41, 42]

$$\lambda_{i,T}^{0} = \lambda_{i,25\,°C}^{0}\,[1 + \alpha\,(T - 25\,°C)] \tag{9}$$

Using equation 9, temperature-corrected limiting molar conductivities ($\lambda_i^0$) for $Li^+$, $Cl^-$, and $H^+$ were calculated over the range -40 °C to 80 °C. These corrected ionic conductivities were subsequently incorporated into the Henderson equation to evaluate the temperature dependence of the liquid junction potential between the Ag/AgCl | 5.49M LiCl RE with 1M HCl electrolyte over the range −40 to 80 °C.

The full conductivity measurements and complete derivation for the temperature coefficient and the resulting temperature-corrected ionic conductivities for $Li^+$, $Cl^-$, and $H^+$ are provided in the Supplementary Information (Tables S4 and S5). The corresponding variation of the calculated liquid-junction potential between the Ag/AgCl | 5.49M LiCl RE with 1M HCl electrolyte with temperature is shown in Figure 4b.

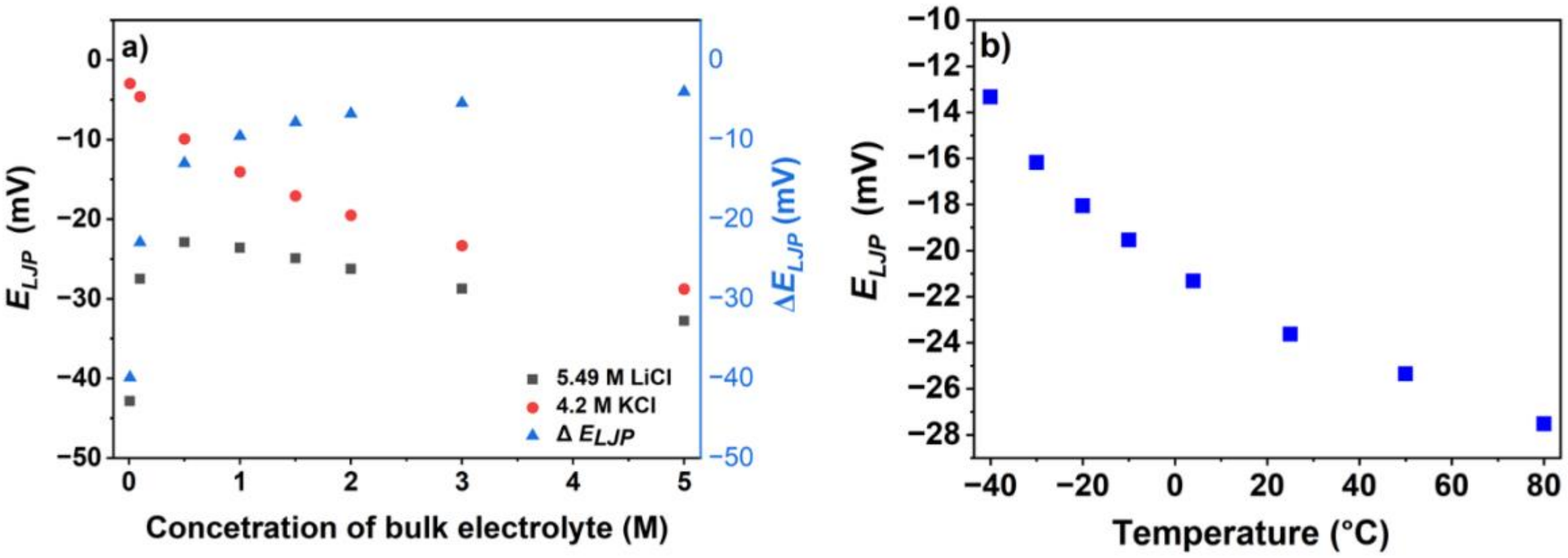

**Figure 4. (a)** Calculated liquid junction potential ($E_{LJP}$) between Ag/AgCl | 5.49M LiCl RE and different HCl concentration solutions at 25 °C, The secondary axis shows $\Delta E_{LJP}$, the difference relative to a conventional Ag/AgCl | 4.2M KCl reference electrode. **(b)** Temperature dependence of ($E_{LJP}$) for the Ag/AgCl | 5.49M LiCl RE with 1M HCl electrolyte over the range −40 to 80 °C.

### *pH-Dependent Behaviour*

Open-circuit potential (OCP) measurements were conducted at pH levels of 0, 1, 4, and 7 at 25 °C for 24 hours, as shown in Figure 5a. A picture of the experimental setup is shown in Figure S3 of the Supplementary Information. The results demonstrated a steady increase in potential with increasing pH, primarily due to the Nernstian dependence of electrode potential on proton concentration [$H^+$]. All pH-dependent OCP measurements presented in Fig. 5 a are reported without correction for liquid-junction potential.

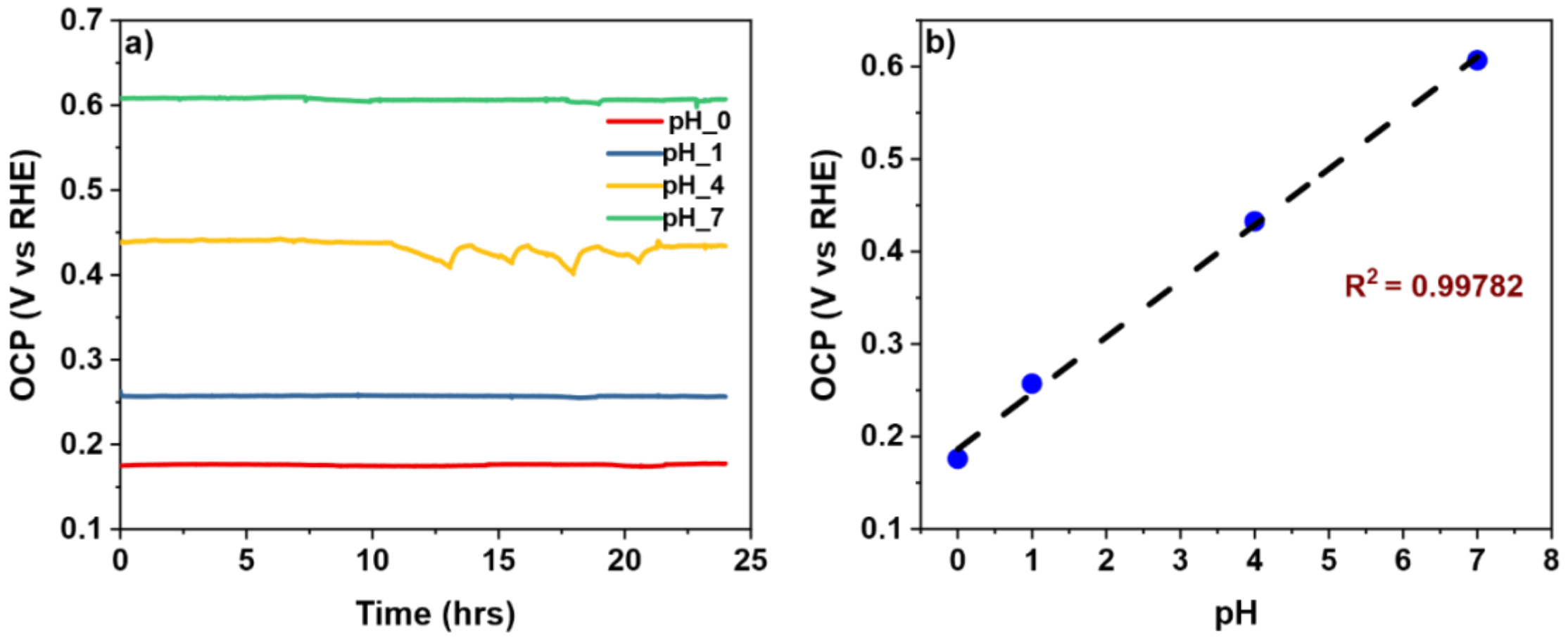

**Figure 5. (a)** OCP of the Ag/AgCl | 5.49M LiCl-based RE vs RHE over 24 hours at varying pH levels at 25 °C, **(b)** Dependence of measured OCP on pH after 24 hours

The OCP was continuously monitored for 24 hours under each pH condition. The Ag/AgCl | 5.49M LiCl reference electrode maintained excellent temporal stability throughout the measurement period. The RHE exhibited occasional minor potential variations due to hydrogen bubble formation from the counter RHE electrode. The reference system returned to a stable baseline after manual bubble removal, demonstrating that our RE operated unaffected by these artifacts. The fitted linear relationship (Figure 5(b) between OCP for the Ag/AgCl | 5.49 M LiCl RE as a function of pH was $E_{Ag/AgCl\,|\,5.49M\ LiCl} = 0.0606 \times pH + 0.1863$ with an $R^2 = 0.9978$. The measured slope of 60.6 mV/pH was close to the theoretical value of 59.2 mV/pH for a Nernstian response. The linear pH dependence showed that the custom reference electrode functioned identically to standard Ag/AgCl references in saturated KCl solution yet provided superior thermal and environmental stability for use in harsh environments.

## Conclusion:

The Ag/AgCl | 5.49M LiCl reference electrode maintained excellent thermal stability and electrochemical reliability across a broad temperature range (−40 °C to 80 °C), making it suitable for use in extreme environments such as space missions to the Moon, Mars, and the ocean worlds around Jupiter and Saturn. The high chloride activity of the LiCl formulation sustained a consistent reference potential without phase separation under low temperature conditions. The RE’s true potential was calculated and then experimentally validated through OCP measurements with LJP correction via the Henderson equation and yielded strong agreement across pH values. The Nernst equation calculation gave 0.155 V vs RHE at pH = 0, while the LJP-corrected experimental value was 0.152 V vs RHE at pH = 0, with a Nernstian pH dependence (~60 mV/pH) confirming stability across the tested range. Overall, this system is a stable, aqueous Ag/AgCl reference electrode with an extended operating temperature window enabling accurate potential measurements in low-temperature environments.

## ASSOCIATED CONTENT

### Supporting Information

Liquid junction potential calculation, $E_{LJP}$ table between LiCl and HCl with $E_{LJP}$ difference between conventional Ag/AgCl RE, Voltage drift ($E_{1/2}$) table, EDAX spectra, Experimental conductivity measurement details, temperature coefficient derivations, Temperature-dependent Ionic conductance calculation, 5.49M molar conductivity table and graph with respect to temperature, temperature-dependent limiting molar conductance values ($\lambda_i^0$) for $Li^+$, $Cl^-$, and $H^+$, and the corresponding $E_{LJP}$ and digital photograph of the experimental setup.

## AUTHOR INFORMATION

### Corresponding Author

Shrihari Sankarasubramanian - Department of Biomedical and Chemical Engineering, The University of Texas at San Antonio, One UTSA Circle, San Antonio, Texas-78249, United States. ORCID : 0000-0002-0338-4009. Email: Shrihari.sankarasubramanian@utsa.edu

### Authors

Vijay Vaiyadurai - Department of Biomedical and Chemical Engineering, The University of Texas at San Antonio, One UTSA Circle, San Antonio, Texas-78249, United States. ORCID: 0009-0007-6107-9911.

### Author Contributions

S.S conceived the research, designed the experiments, obtained support, analyzed data, and edited the manuscript. V.V contributed to experimental design, carried out all experiments, analyzed the data, and wrote the first draft of the manuscript.

## ACKNOWLEDGMENTS

This project was partly funded through a NASA Small Business Technology Transfer (STTR) Phase 2 sub-award from Faraday Technology Ltd. (prime award # 80NSSC25CA026) S.S gratefully acknowledges start-up support from the University of Texas at San Antonio. V.V gratefully acknowledge the financial supported by the Klesse Chemical Engineering Ph.D. Fellowship from the Department of Biomedical Engineering and Chemical Engineering at the University of Texas at San Antonio. V.V also received an Electrochemical Society (ECS) travel grant to present earlier versions of this work at the $248^{th}$ ECS conference. The Kleberg Advanced Microscopy Center (KAMC) at the University of Texas at San Antonio is acknowledged for facilitating the acquisition of the electron microscopy data presented herein.

# Table of contents graphic

For Table of Contents Only

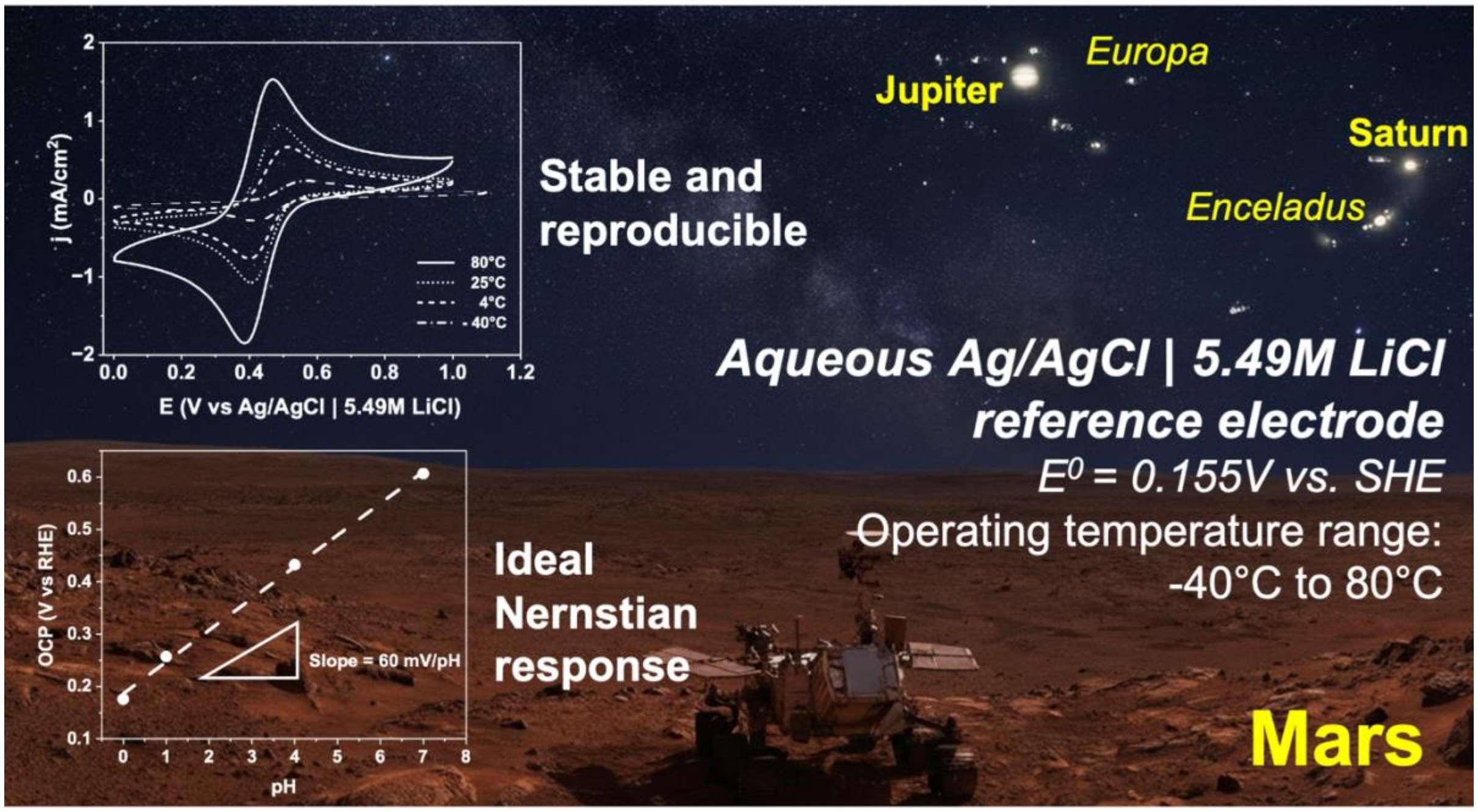

# Supporting Information

## A Stable Aqueous Silver/Silver Chloride Reference Electrode with an Operational Temperature Window from 233K to 353K for Extreme Environments and Space Applications

Vijay Vaiyadurai[1] and Shrihari Sankarasubramanian [1,2,*]

[1] Department of Biomedical Engineering and Chemical Engineering, University of Texas at San Antonio, San Antonio, TX 78249, USA.

[2] Department of Mechanical, Aerospace and Industrial Engineering, University of Texas at San Antonio, San Antonio, TX 78249, USA.

[*] Corresponding author e-mail: shrihari.sankarasubramanian@utsa.edu

## Table of Contents

## Liquid Junction Potential ($E_{LJP}$) calculation:

To account for the potential offset at the interface between the internal reference electrolyte (5.49M LiCl) and the external electrolyte (1M HCl), the liquid junction potential ($E_{LJP}$) was calculated using the Henderson equation:[1, 2]

$$E_{LJP} = \frac{RT}{F} \cdot \frac{(U_A - V_A) - (U_B - V_B)}{\left((U_A + V_A) + (U_B + V_B)\right)} \cdot \ln\left(\frac{U'_A + V'_A}{U'_B + V'_B}\right) \tag{1}$$

Where: R=8.314 $J \cdot mol^{-1} \cdot K^{-1}$ is the universal gas constant, T=298.15 K (25°C) and F= 96485 $C \cdot mol^{-1}$ is the Faraday constant.

Ion transport terms:

$$U = \Sigma\, C_+ \, \lambda_+^0$$

$$V = \Sigma\, C_- \lambda_-^0$$

$$U' = \Sigma\, C_+ \, \lambda_+^0 |z_+|$$

$$V' = \Sigma\, C_- \, \lambda_-^0 |z_-|$$

$C_+$: Cation Concentration (M

$C_-$: Anion Concentration (M)

$\lambda_+^0$: Limiting cationic conductivity ($S.cm^2.mol^{-1}$)

$\lambda_-^0$: Limiting Anionic conductivity ($S.cm^2.mol^{-1}$)

z: Ion Valence

**Table S1:** Equivalent limiting conductivity ($\lambda^0$) values at infinite dilution (25°C) from the handbook of chemistry and input parameters [1]

| Ion | z | $\lambda^0$ ($S.cm^2.mol^{-1}$) | Solution A (5.49M LiCl) | Solution B (1M HCl) |
| --- | --- | --- | --- | --- |
| $Li^+$ | +1 | 38.66 | 5.49M | 0 |
| $Cl^-$ | -1 | 76.31 | 5.29 M | 1.0 M |
| $H^+$ | +1 | 349.65 | 0 | 1.0 M |

We applied above parameters into the Henderson equation to estimate the liquid junction potential ($E_{LJP}$) between: Solution A: 5.49M LiCl, Solution B: 1M HCl. The calculated $E_{LJP}$ between this solution is -23.6 mV pH 0. This $E_{LJP}$ value was used to correct true potential of our custom Ag/AgCl | 5.49M LiCl reference electrode.

**Table S2.** Calculated liquid junction potentials ( $E_{LJP}$) at 25 °C for the Ag/AgCl | 5.49M LiCl reference electrode and a conventional Ag/AgCl | 4.2M KCl reference electrode against external HCl solutions (0.01–5M), determined using the Henderson equation. The table also reports the difference in junction potential, $\Delta E_{LJP}$, between the two reference electrode systems.

| Solution A<br>LiCl | Solution B<br>(HCl) | Liquid Junction Potential for 5.49M LiCl<br>($E_{LJP}$) (mV) | Liquid Junction Potential for 4.2M KCl<br>($E_{LJP}$) (mV) | Difference<br>$\Delta E_{LJP}$<br>(mV) |
| --- | --- | --- | --- | --- |
| 5.49 M & 4.2M KCl | 0.01 M | -42.87 | -2.97 | -39.90 |
| | 0.1 M | -27.52 | -4.60 | -22.92 |
| | 0.5 M | -22.90 | -9.92 | -12.98 |
| | 1M | -23.62 | -14.06 | -9.56 |
| | 1.5M | -24.93 | -17.09 | -7.84 |
| | 2M | -26.28 | -19.52 | -6.76 |
| | 3M | -28.75 | -23.34 | -5.41 |
| | 5M | -32.78 | -28.77 | -4.01 |

**Table S3:** Voltage drift ($E_{1/2}$) over 495 cycles across −40 to 80 °C.

| Temperature<br>(℃) | Cycles | $E_{pa}$<br>(mV) | Epc<br>(mV) | $E_{1/2}$<br>(mV) | Voltage drift over 6 months<br>( \|mV\| ) |
| --- | --- | --- | --- | --- | --- |
| 80 | $5^{th}$ | 467.62 | 387.48 | 427.55 | 10.72 |
| | $100^{th}$ | 467.60 | 387.47 | 427.54 | |
| | $200^{th}$ | 467.62 | 387.48 | 427.55 | |
| | $300^{th}$ | 467.61 | 387.48 | 427.54 | |
| | $400^{th}$ | 467.60 | 387.48 | 427.54 | |
| | $500^{th}$ | 467.61 | 387.48 | 427.54 | |
| 50 | $5^{th}$ | 477.61 | 392.48 | 435.05 | 15.99 |
| | $100^{th}$ | 477.62 | 392.46 | 435.04 | |
| | $200^{th}$ | 477.62 | 392.45 | 435.04 | |
| | $300^{th}$ | 477.64 | 392.45 | 435.05 | |
| | $400^{th}$ | 477.62 | 392.45 | 435.04 | |
| | $500^{th}$ | 477.65 | 392.47 | 435.06 | |
| 25 | $5^{th}$ | 492.71 | 402.53 | 447.62 | 35.72 |
| | $100^{th}$ | 492.69 | 402.50 | 447.59 | |
| | $200^{th}$ | 492.70 | 402.49 | 447.59 | |
| | $300^{th}$ | 492.69 | 402.50 | 447.60 | |
| | $400^{th}$ | 492.68 | 402.48 | 447.58 | |
| | $500^{th}$ | 492.70 | 402.50 | 447.60 | |
| 4 | $5^{th}$ | 512.70 | 397.50 | 455.10 | 15.52 |
| | $100^{th}$ | 512.71 | 397.49 | 455.10 | |
| | $200^{th}$ | 512.71 | 397.49 | 455.10 | |
| | $300^{th}$ | 512.71 | 397.50 | 455.10 | |
| | $400^{th}$ | 512.73 | 397.49 | 455.11 | |
| | $500^{th}$ | 512.71 | 397.47 | 455.09 | |

| Temperature (°C) | Cycles | $E_{pa}$ (mV) | $E_{pc}$ (mV) | $E_{1/2}$ (mV) | Voltage drift over 6 months ( $\lvert$mV$\rvert$ ) |
|---|---|---|---|---|---|
| -10 | $5^{th}$ | 517.72 | 422.49 | 470.11 | 9.18 |
| | $100^{th}$ | 517.71 | 422.47 | 470.09 | |
| | $200^{th}$ | 517.71 | 422.47 | 470.09 | |
| | $300^{th}$ | 517.74 | 422.48 | 470.11 | |
| | $400^{th}$ | 517.73 | 422.48 | 470.11 | |
| | $500^{th}$ | 517.73 | 422.49 | 470.11 | |
| -20 | $5^{th}$ | 531.16 | 427.90 | 479.53 | 112.76 |
| | $100^{th}$ | 531.14 | 427.84 | 479.49 | |
| | $200^{th}$ | 531.12 | 427.81 | 479.47 | |
| | $300^{th}$ | 531.10 | 427.81 | 479.45 | |
| | $400^{th}$ | 531.13 | 427.80 | 479.46 | |
| | $500^{th}$ | 531.12 | 427.79 | 479.45 | |
| -30 | $5^{th}$ | 556.38 | 422.83 | 489.61 | 64.46 |
| | $100^{th}$ | 556.31 | 422.74 | 489.53 | |
| | $200^{th}$ | 556.33 | 422.77 | 489.55 | |
| | $300^{th}$ | 556.35 | 422.74 | 489.55 | |
| | $400^{th}$ | 556.34 | 422.75 | 489.54 | |
| | $500^{th}$ | 556.36 | 422.76 | 489.56 | |
| -40 | $5^{th}$ | 571.52 | 422.83 | 497.18 | 44.86 |
| | $100^{th}$ | 571.47 | 422.76 | 497.12 | |
| | $200^{th}$ | 571.50 | 422.77 | 497.14 | |
| | $300^{th}$ | 571.52 | 422.81 | 497.17 | |
| | $400^{th}$ | 571.46 | 422.74 | 497.10 | |
| | $500^{th}$ | 571.50 | 422.79 | 497.15 | |

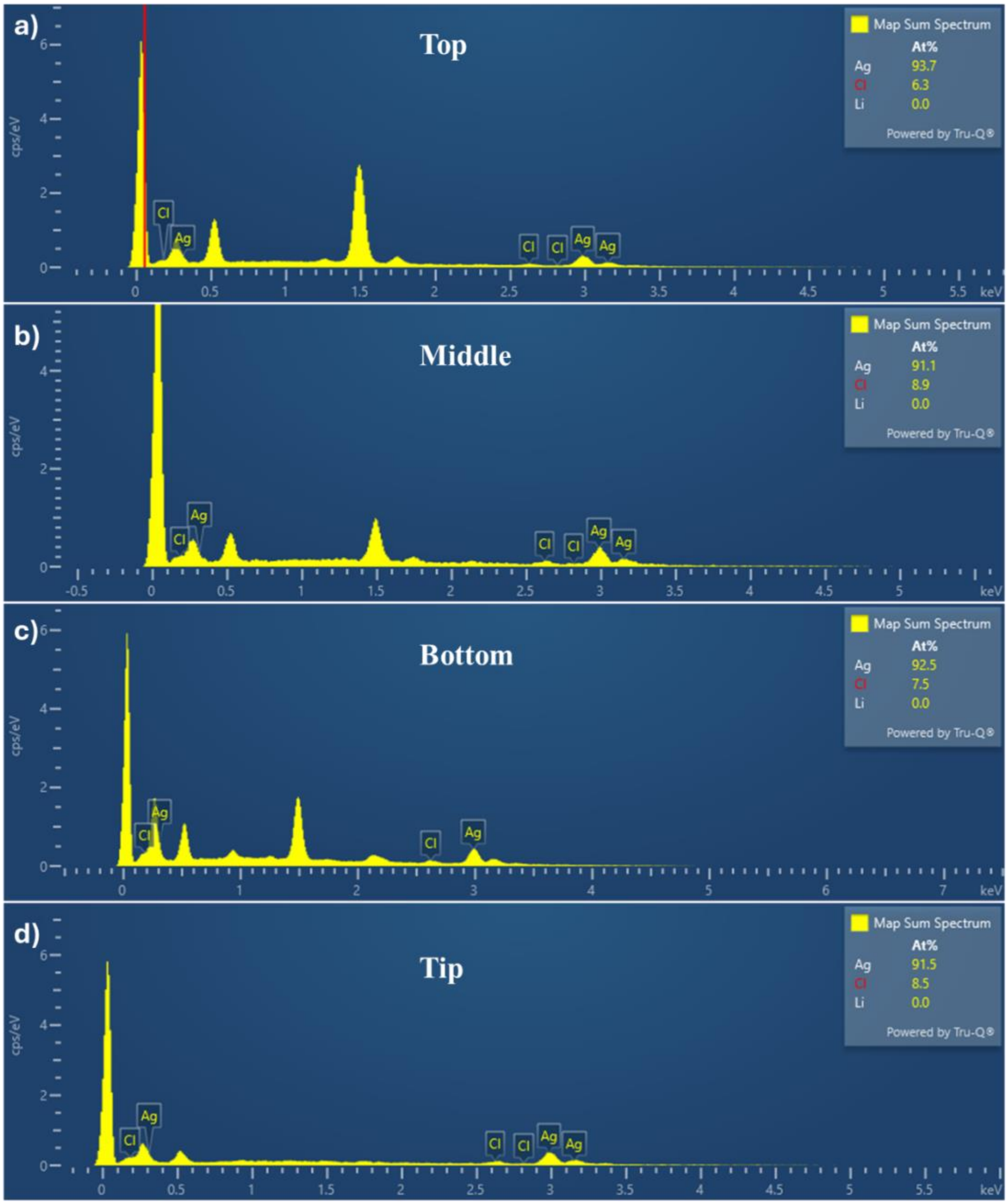

**Figure S1.** EDAX spectra from the (a) top, (b) middle, (c) bottom, and (d) tip regions of the Ag wire after conditioning in 5.49M LiCl, showing only Ag and Cl signals with no detectable Li, confirming uniform $AgCl_{(s)}$ formation along the electrode surface.

## Experimental determination of conductivity:

Electrochemical impedance spectroscopy (EIS) measurements were performed using a two-electrode configuration to evaluate the temperature-dependent conductivity of a 5.49M LiCl electrolyte over the range −40 to 80 °C. Stainless steel 316 sheet (geometric area 1.4 $cm^2$) were used as both the working and counter electrodes, separated by a fixed distance of 2 cm. Impedance spectra were recorded over a frequency range of 100 kHz to 1 Hz. At each temperature, three independent measurements were collected with a 10-minute equilibration interval, and the average solution resistance was used for analysis.

The electrolyte conductivity ($\kappa$) and corresponding molar conductivity ($\Lambda$) were calculated using the standard cell constant relationship and concentration conversion factors. The calculated conductivity and molar conductivity values at each temperature are reported in Table S4**.**

## Temperature dependence of molar conductivity:

The total limiting molar conductance of a 1:1 electrolyte can be written as the sum of the individual ionic contributions:

$$\Lambda^0 = \lambda_+^0 + \lambda_-^0 \tag{2}$$

Differentiating with respect to temperature gives:

$$\frac{\partial \Lambda^0}{\partial T} = \frac{\partial \lambda_+^0}{\partial T} + \frac{\partial \lambda_-^0}{\partial T} \tag{3}$$

Following the customary definition of the temperature coefficient ($\alpha$) for ionic conductance, the temperature dependence of each ionic term is written as: [3, 4]

$$\frac{\partial \lambda_{\mathrm{i}}^0}{\partial T} = \alpha_i \lambda_i^0$$

Substituting into the equation (3) yields:

$$\frac{\partial \Lambda^0}{\partial T} = \alpha_+ \lambda_+^0 + \alpha_- \lambda_-^0 \tag{4}$$

In these analyses, it is assumed that the temperature coefficients of the cation and anion are equal, i.e.,

$$\alpha_+ = \alpha_- = \alpha$$

With this assumption, the expression simplifies to:

$$\frac{\partial \Lambda^0}{\partial T} = \alpha(\lambda_+^0 + \lambda_-^0) = \alpha \Lambda^0 \tag{5}$$

Rearranging gives the working definition of the temperature coefficient: [3, 4]

$$\alpha = \frac{1}{\Lambda^0} \left(\frac{\partial \Lambda}{\partial T}\right) (\text{deg}^{-1}) \tag{6}$$

This expression was used to determine the temperature coefficient from the slope of the experimentally measured molar conductivity versus temperature. The resulting $\alpha$ values were then applied in the first-order temperature-dependent conductance relation: [3, 4]

$$\lambda^0_{i,T} = \lambda^0_{i,25\,°\text{C}} \left[1 + \alpha \, (T - 25 \, °\text{C})\right] \tag{7}$$

which is customarily assumed for ionic conductance and was employed here using experimentally determined temperature coefficients.

## Determination of temperature coefficient ($\alpha$)

The experimentally determined molar conductivity values, $\Lambda$ of the 5.49M LiCl solution does not follow a single linear trend when plotted as a function of temperature are shown in Figure S4**.** Therefore, the temperature range was divided into two regions and treated separately. Linear fits of $\Lambda$ versus temperature were performed for the high-temperature region (80, 50, and 25 °C) and the low-temperature region (4 to −40 °C).

### High-temperature region (80, 50, 25 °C)

From the linear fit of molar conductivity versus temperature:

$$\frac{d\Lambda}{dT} = \frac{38.8547 - 20.9970}{80 - 25} = \frac{17.8577}{55} = 0.3246 \ \text{S.cm}^2\text{.mol}^{-1}\text{.°C}^{-1}$$

$$\alpha = \frac{1}{{\Lambda^0}_{i,25\,°\text{C}}} \left(\frac{d\Lambda}{dT}\right) = \frac{1}{20.9970} \times 0.3246 = 0.0155 \ °\text{C}^{-1}$$

### Low-temperature region (4, −10, −20, −30, −40 °C)

From the linear fit:

$$\frac{d\Lambda}{dT} = \frac{9.0578 - 17.2071}{-40 - 4} = \frac{-8.1493}{-44} = 0.1852 \ \text{S.cm}^2\text{.mol}^{-1}\text{.°C}^{-1}$$

$$\alpha = \frac{1}{{\Lambda^0}_{i,4\,°\text{C}}} \left(\frac{d\Lambda}{dT}\right) = \frac{1}{17.2071} \times 0.1852 = 0.0108 \ °\text{C}^{-1}$$

Thus, two temperature coefficients were obtained:

1. $\alpha_{\text{high temp range}} = 0.0155\ °C^{-1}$
2. $\alpha_{\text{low temp range}} = 0.0108\ °C^{-1}$

## Temperature-dependent Ionic conductance calculation

The temperature dependence of limiting ionic molar conductance was evaluated using the following relation:

$$\lambda_{i,T}^{0} = \lambda_{i,25\,°C}^{0}\ [1 + \alpha\ (T - 25\,°C)]$$

where $\lambda_{i,25\,°C}^{0}$ is the limiting ionic conductance value at 25 °C mentioned in Table S1. The experimentally determined $\alpha_{\text{high}}$ and $\alpha_{\text{low}}$ values were applied to $Li^+$ and $Cl^-$ ions in their respective temperature ranges, while the literature value of $\alpha_{H^+} = 0.0139\ °C^{-1}$ was used for $H^+$.[4]

The resulting temperature-dependent ionic conductance values for $Li^+$, $Cl^-$, and $H^+$, along with the corresponding liquid junction potential ($E_{LJP}$) between 5.49M LiCl and 1M HCl, were calculated using the Henderson equation (with temperature explicitly included in the equation), and are summarized in Table S5.

**Table S4:** Temperature-dependent EIS measurements and calculated solution resistance, conductivity ($\kappa$), and molar conductivity ($\Lambda$) of a 5.49M LiCl electrolyte.

| Temperature ( °C) | Measured Resistance 1 (ohm) | Measured Resistance 2 (ohm) | Measured Resistance 3 (ohm) | Standard Deviation | Standard error | Average resistance (ohm) | Resistivity ($\rho$) (ohm.cm) | Conductivity ($\kappa$) (S.cm) | Molar Conductivity ($\Lambda$) (S. $cm^{-2}$. $mol^{-1}$) |
|---|---|---|---|---|---|---|---|---|---|
| 80 | 6.728 | 6.651 | 6.570 | 0.065 | 0.037 | 6.650 | 4.688 | 0.213 | 38.855 |
| 50 | 9.546 | 9.192 | 8.804 | 0.303 | 0.175 | 9.180 | 6.472 | 0.155 | 28.144 |
| 25 | 12.425 | 12.490 | 12.000 | 0.218 | 0.126 | 12.305 | 8.675 | 0.115 | 20.997 |
| 4 | 14.876 | 14.996 | 15.173 | 0.122 | 0.070 | 15.015 | 10.586 | 0.094 | 17.207 |
| -10 | 17.543 | 17.677 | 17.780 | 0.097 | 0.056 | 17.667 | 12.455 | 0.080 | 14.625 |
| -20 | 18.903 | 19.430 | 19.410 | 0.244 | 0.141 | 19.248 | 13.570 | 0.074 | 13.423 |
| -30 | 23.411 | 23.551 | 23.547 | 0.065 | 0.038 | 23.503 | 16.569 | 0.060 | 10.993 |
| -40 | 30.897 | 26.959 | 27.717 | 1.706 | 0.985 | 28.524 | 20.110 | 0.050 | 9.058 |

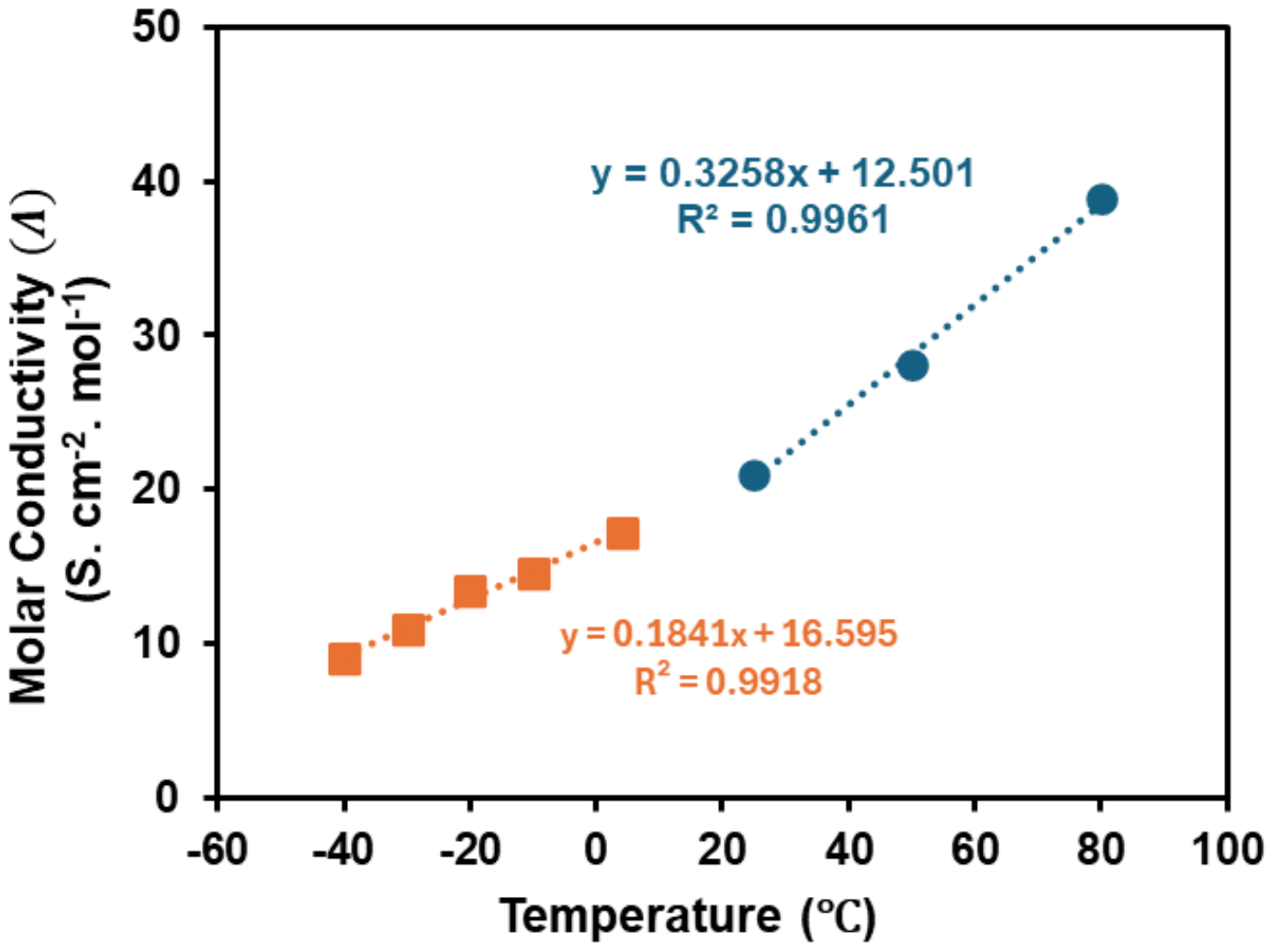

**Figure S2:** Measured molar conductivity ($\Lambda$) of 5.49M LiCl as a function of temperature

**Table S5:** Temperature-dependent limiting ionic molar conductance values ($\lambda_i^0$) for $Li^+$, $Cl^-$, and $H^+$, and the corresponding liquid junction potentials ($E_{LJP}$ between 5.49M LiCl and 1M HCl solution. Calculated using the temperature dependence relationship and experimentally measured temperature coefficients.

| **Temperature ( °C)** | $\boldsymbol{\lambda^0_{Li^+,T}}$ **(S.$cm^{-2}$. $mol^{-1}$)** | $\boldsymbol{\lambda^0_{Cl^-,T}}$ **(S. $cm^{-2}$. $mol^{-1}$)** | $\boldsymbol{\lambda^0_{H^+,T}}$ **(S. $cm^{-2}$. $mol^{-1}$)** | $\boldsymbol{E_{LJP}}$ **(mV)** |
| --- | --- | --- | --- | --- |
| 80 | 71.618 | 141.364 | 616.957 | -27.528 |
| 50 | 53.641 | 105.880 | 471.153 | -25.357 |
| 25 | 38.660 | 76.310 | 349.650 | -23.632 |
| 4 | 29.892 | 59.003 | 247.587 | -21.318 |
| -10 | 24.047 | 47.465 | 179.545 | -19.552 |
| -20 | 19.871 | 39.223 | 130.944 | -18.064 |
| -30 | 15.696 | 30.982 | 82.343 | -16.180 |
| -40 | 11.521 | 22.740 | 33.741 | -13.332 |

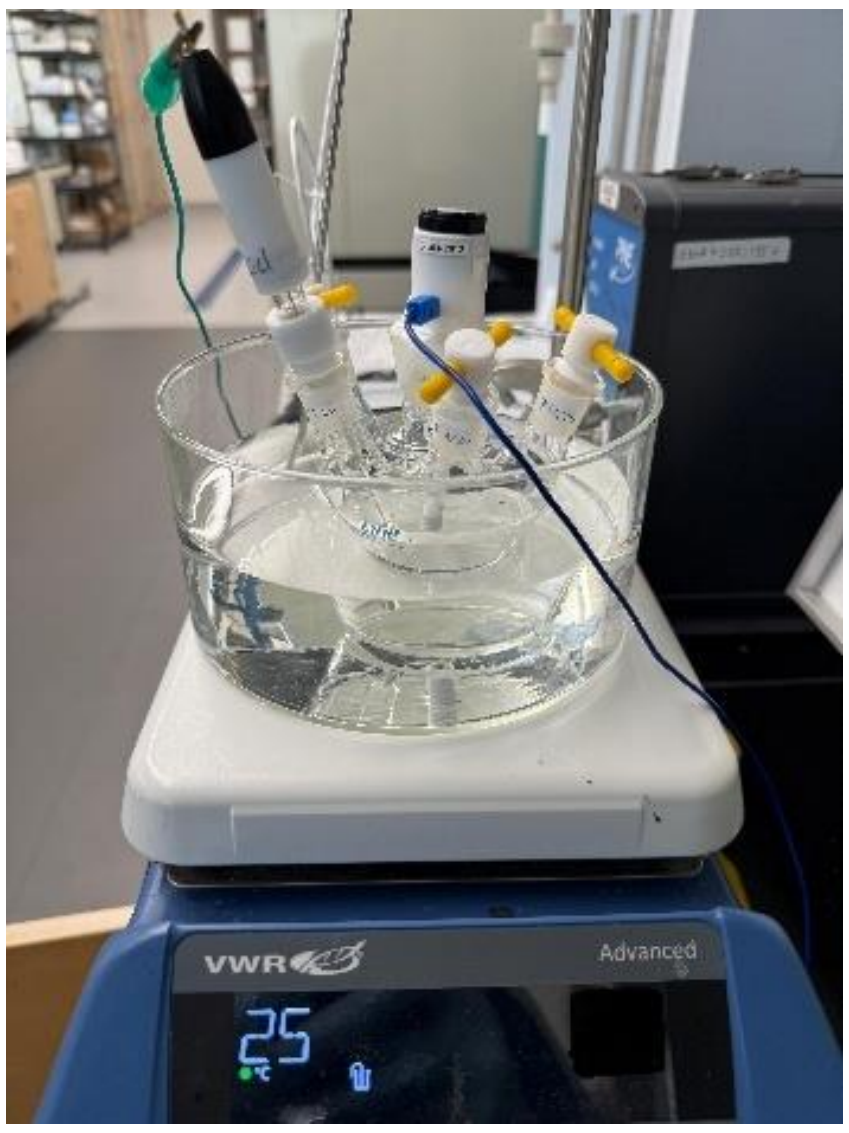

**Figure S3:** Digital photograph of the electrochemical cell for the OCP measurements (Ag/AgCl | 5.49M LiCl electrode vs RHE)